# High-Memory Masked Convolutional Codes with Directed-Graph Decryption: a New Framework for Niederreiter-Type Post-Quantum Cryptography

Meir Ariel

School of Electrical and Computer Engineering, Faculty of Engineering,
Tel Aviv University, Tel Aviv, Israel
meirariel@tauex.tau.ac.il

## *Abstract*

*This paper develops a new approach to Niederreiter-type post-quantum public-key cryptography by combining high-memory convolutional coding, structural obfuscation, and directed-graph decoding. At the core of the proposed architecture is a scalar parity-check representation of a high-memory masked convolutional code, whose underlying structure is concealed through dense stochastic perturbations and nonsingular matrix transformations. These operations produce a public-key matrix with characteristics resembling those of an unstructured random code, substantially complicating attempts to recover its hidden algebraic properties. While the resulting cryptosystem is designed to withstand known structural attacks, its security against generic code-based decryption methods is evaluated using established information-set decoding complexity estimates. Computational attack costs exceed those of McEliece and Niederreiter constructions by factors greater than $2^{200}$. A distinguishing feature of the framework is its graph-based decryption methodology, in which multiple syndrome-dependent trellises are assembled dynamically from predefined decoding components. This architecture enables authorized users to recover encrypted information efficiently despite the complexity introduced by the masking process and provides a natural foundation for parallel processing in both hardware and software. Furthermore, the convolutional structure permits arbitrary message lengths and, message-independent computational complexity per information bit, with decryption effort growing linearly with message length. By integrating cryptographic obfuscation with computationally efficient directed-graph decoding, the proposed framework offers an alternative foundation for scalable, high-security post-quantum encryption.*

## 1. Introduction

The foundations of code-based public-key cryptography were established by McEliece in 1978 [1], through a cryptosystem constructed from binary Goppa codes. The underlying principle is to exploit the computational asymmetry between decoding with knowledge of a code's hidden structure and decoding when that structure is unavailable. In the McEliece construction, the generator matrix of an efficiently decodable code is obscured through invertible transformations, producing a public matrix from which the original code structure is difficult to recover. Encryption combines the encoded message with a deliberately generated error pattern, whereas decryption relies on the secret code structure to remove the errors and reconstruct the transmitted information.

Over the following decades, considerable research has focused on extending the McEliece paradigm to other families of error-correcting codes [2–3]. Although these alternatives have introduced new design possibilities, many have subsequently been shown to contain exploitable structural properties or other cryptographic weaknesses. The original Goppa-code construction has therefore remained an important reference point for code-based post-quantum cryptography. Classic McEliece reached the fourth round of the NIST Post-Quantum Cryptography (PQC) standardization process [4], although it was not ultimately selected as a standard. Broader discussions of code-based cryptographic constructions, their underlying security assumptions, and their position within the PQC landscape can be found in [5–6].

Despite its extensive history of cryptanalytic scrutiny, Classic McEliece presents certain challenges in terms of design flexibility and implementation. In particular, its dependence on binary Goppa codes constrains the available combinations of code parameters, error-correction capability, and computational requirements. Furthermore, the large public keys associated with the construction may complicate its integration into systems with limited memory or communication resources.

An alternative approach was introduced by Ariel [7–8], who proposed a cryptographic architecture employing high-memory convolutional codes combined with random masking and deliberately introduced noise. Rather than relying on a conventional algebraic block-code construction, this methodology utilizes convolutional-code structures whose parameters can be selected to accommodate different security and performance requirements. Dense masking and invertible matrix transformations are applied to conceal the underlying code, yielding public generator matrices with random-like characteristics and reducing the visibility of structural properties that could otherwise facilitate cryptanalysis [9]. The substantial error-correction capabilities achievable with appropriately designed convolutional codes also permit larger error weights, increasing the estimated complexity of generic decoding attacks. For the parameter sets examined in [7–8], the resulting attack-complexity estimates exceed those of selected Classic McEliece configurations by factors greater than $2^{200}$. Additional characteristics of this architecture include flexible message dimensions, decoding complexity that can scale linearly with the processed data length for fixed code parameters, and the potential for efficient parallel hardware and software realizations.

A closely related but structurally distinct formulation of code-based public-key cryptography was introduced by Niederreiter in 1986 [10]. Whereas the McEliece system employs a generator matrix to encode information before introducing errors, the Niederreiter construction uses a public parity-check matrix to transform a low-weight error vector into its corresponding syndrome. In the original formulation, the plaintext representation is associated with a coset leader, namely a minimum-Hamming-weight vector within a specified coset. Encryption computes the syndrome of the selected error vector using the public parity-check matrix. The legitimate recipient recovers the error vector by exploiting a secret transformation that reveals an efficiently decodable code.

The fundamental computational challenge underlying this construction is syndrome decoding: given a parity-check matrix and a syndrome, determine an error vector of sufficiently low Hamming weight that produces the specified syndrome. The general syndrome decoding problem is NP-hard, and no polynomial-time algorithm is known for arbitrary instances. As established in [11], appropriately parameterized McEliece and Niederreiter constructions are closely related in terms of their security properties. Consequently, conventional Niederreiter implementations based on Goppa codes encounter several of the same design constraints as Classic McEliece, particularly regarding parameter flexibility, public-key dimensions, and the choice of decoding architecture.

The present work develops a Niederreiter-type cryptographic framework in which the public key is constructed from masked high-memory parity-check matrices derived from convolutional codes [21]. This formulation extends the generator-matrix methodology of [7–8] while introducing a fundamentally different decryption mechanism based on dynamically constructed directed graphs. The proposed architecture combines the structural flexibility of convolutional coding with multiple layers of masking and secret transformations, allowing legitimate recipients to recover low-weight error vectors without exposing the decoding structure through the public key.

A distinguishing feature of the proposed method is the use of **syndrome-dependent directed-graph decoders**, referred to as *syndrome trellises*. These graphs are assembled during decryption from predefined structural components and are used to identify error sequences compatible with the received syndrome. Because the masking and transformation procedures may generate multiple candidate decoding instances, the receiver constructs and evaluates an array of syndrome trellises. The final plaintext is selected through a minimum-weight criterion, supplemented where appropriate by additional validation mechanisms.

The proposed framework has several important features:

- **Flexible code architecture:** The construction accommodates a broad range of convolutional-code configurations, allowing code rate, memory, error-correction capability, and other parameters to be selected according to the desired cryptographic and implementation requirements.
- **Structural concealment and increased decoding difficulty:** Dense masking and invertible transformations produce public parity-check matrices designed to obscure the underlying convolutional structure. The ability to employ higher-weight error vectors can further increase the estimated complexity of information-set decoding and related attacks. For the parameter sets considered, the estimated attack-complexity advantage over selected conventional Niederreiter configurations exceeds a factor of $2^{200}$.
- **Scalability and computational efficiency:** The convolutional formulation supports variable-length plaintext representations without requiring an entirely different code family for each message dimension. Under fixed code parameters and a polynomially bounded candidate set, the decryption procedure can exhibit linear complexity with respect to the processed sequence length.
- **Directed-graph decryption:** The proposed syndrome-trellis architecture provides a systematic mechanism for reconstructing low-weight error sequences from their syndromes. Its regular state-transition structure is particularly suitable for parallel processing and efficient hardware or software implementations.

The main contributions of this work can be summarized as follows:

1. **A new Niederreiter-type construction based on masked convolutional codes.** The previously introduced generator-matrix cryptographic methodology is reformulated using high-memory parity-check matrices, establishing a syndrome-based public-key framework with additional structural and parameter-selection flexibility.
2. **A directed-graph approach to cryptographic decryption.** A new decoding architecture is developed in which syndrome-dependent directed graphs provide the computational foundation for recovering encrypted error vectors.
3. **Dynamic construction of syndrome trellises.** A systematic procedure is introduced for assembling decoding graphs from predefined components according to the received syndrome, enabling maximum-likelihood sequence estimation through trellis-based processing.
4. **Resolution of decoding ambiguity.** A method is presented for examining multiple candidate syndrome trellises and identifying the most likely plaintext through minimum-Hamming-weight selection, with optional consistency checks to distinguish between competing candidates.

5. **Evaluation of computational complexity and cryptographic resistance.** The proposed decryption procedure is analyzed in relation to code parameters, sequence length, and the number of candidate decoding graphs. The security evaluation considers generic decoding attacks and provides quantitative comparisons with established code-based cryptosystems.

6. **An illustrative implementation example.** A complete numerical example demonstrates the successive stages of key construction, syndrome generation, directed-graph assembly, candidate evaluation, and plaintext recovery.

The remainder of the paper is structured as follows. Section 2 establishes the mathematical construction of the masked parity-check matrices and the associated public and private keys. Section 3 describes the encryption procedure and the generation of low-weight error vectors. Section 4 develops the directed-graph representation and the construction of syndrome-trellis arrays, followed by the complete decryption algorithm in Section 5. Section 6 presents a worked example illustrating the proposed operations. Section 7 examines computational complexity, potential cryptanalytic attacks, and comparative security estimates. Section 8 concludes the paper with a discussion of the principal results and their implications for post-quantum cryptographic design.

# 2. PUBLIC AND PRIVATE KEY CONSTRUCTION

## 2.1. Notation and Mathematical Conventions

The mathematical notation employed in this work is consistent with that introduced in [8]. For clarity and self-containment, the principal conventions are outlined below.

Binary vectors are denoted by bold lowercase letters (e.g., $\boldsymbol{a}$, $\boldsymbol{b}$) while their corresponding polynomial representations are written as $\boldsymbol{a}(x)$, $\boldsymbol{b}(x)$. Where no ambiguity arises, the vector and polynomial forms are used interchangeably. The Hamming weight of a vector $\boldsymbol{a}$ is denoted by $\mathrm{wt}(\boldsymbol{a})$. Throughout the paper, conventional coding-theory notation is adopted: $\boldsymbol{e}$ denotes an error vector, $\boldsymbol{s}$ denotes a syndrome, and polynomial generator or parity-check matrices associated with convolutional codes are denoted by uppercase letters such as $G(x)$ and $H(x)$, with their corresponding scalar representations written as $G$ and $H$. Calligraphic letters, such as $\mathcal{D}$ and $\mathcal{L}$, denote sets of binary vectors.

## 2.2. Overview of the Classical Niederreiter Cryptosystem

Before introducing the proposed masked convolutional-code construction, we summarize the fundamental operations of the conventional Niederreiter cryptosystem. This provides a reference for identifying the structural modifications and decoding mechanisms developed in the subsequent sections.

**Key Generation (Bob)**

Consider a binary $(n, k)$ linear code $C$ capable of correcting up to $t$ errors, with parity-check matrix

$$H \in \mathbb{F}_2^{(n-k) \times n}$$

To conceal the underlying code structure, Bob independently generates two secret matrices:

- An invertible binary matrix $S \in \mathbb{F}_2^{(n-k) \times (n-k)}$,
- A permutation matrix $P \in \mathbb{F}_2^{n \times n}$.

The public parity-check matrix is then obtained through the transformation

$$\widehat{H} = SHP \tag{1}$$

The public key is $(\widehat{H}, t)$, while the private key is $(S, H, P)$.

### Encryption (Alice)

Alice represents the information to be encrypted by a binary error vector $\boldsymbol{e} \in \mathbb{F}_2^n$ with Hamming weight $\mathrm{wt}(\boldsymbol{e}) \leq t$. Using Bob's public parity-check matrix, she calculates the corresponding syndrome:

$$\boldsymbol{s} = \widehat{H}\boldsymbol{e}^T \tag{2}$$

The resulting vector $\boldsymbol{s} \in \mathbb{F}_2^{n-k}$ constitutes the ciphertext transmitted to Bob.

### Cryptanalytic Challenge (Eve)

An adversary intercepting the ciphertext $\boldsymbol{s}$ has access to the public matrix $\widehat{H}$ satisfying

$$\boldsymbol{s} = \widehat{H}\hat{\boldsymbol{e}}^T \tag{3}$$

for a low-weight vector $\hat{\boldsymbol{e}}$. This task is an instance of the syndrome decoding problem. For appropriately selected code parameters, the computational effort required by known generic decoding algorithms can be prohibitively large. The security of the construction additionally depends on preventing an adversary from exploiting structural properties of the public matrix to obtain a more efficient decoding procedure.

### Decryption (Bob)

Bob uses his private key to transform the received syndrome into one associated with the original code $C$. Applying the inverse of $S$ yields

$$\boldsymbol{s}' = S^{-1}\boldsymbol{s} = HP\boldsymbol{e}^T \tag{4}$$

Let $\boldsymbol{e}' = \boldsymbol{e}P$, then

$$\boldsymbol{s}' = H\boldsymbol{e}'^T \tag{5}$$

Using the decoder associated with the code $C$, Bob recovers the unique low-weight vector $\boldsymbol{e}'$, and finally computes

$$\hat{\boldsymbol{e}} = \boldsymbol{e}'P^{-1} \tag{6}$$

Correctness follows directly from the decoding capability of $C$ for all error vectors satisfying $\mathrm{wt}(\boldsymbol{e}) \leq t$. Security relies on selecting a code such that the public matrix $\widehat{H}$ does not reveal exploitable algebraic structure.

## 2.3. Proposed High-Memory Masked Convolutional-Code Construction

Building on the preceding formulation, we introduce a Niederreiter-type cryptographic construction in which the conventional parity-check matrix is replaced by a high-memory masked parity-check matrix derived from a convolutional code (CC). The proposed approach incorporates additional masking operations and secret transformations designed to conceal the underlying convolutional structure while preserving efficient decryption for the legitimate recipient. In contrast to conventional algebraic decoding, plaintext recovery is accomplished through a dedicated directed-graph architecture based on dynamically generated syndrome trellises. The following subsection describes the construction of the corresponding public and private keys, which provide the mathematical foundation for the proposed encryption and decryption procedures.

Denote by $\boldsymbol{p}_i(x)$ a binary polynomial of memory at most $p$

$$\boldsymbol{p}_i(x) = \sum_{j=0}^{p} a_j x^j, \quad a_j \in \mathbb{F}_2 \tag{7}$$

A CC is defined as a set of $n$ constituent polynomials, commonly structured into the form of a *polynomial generator matrix*

$$G(x) = [\boldsymbol{p}_0(x), \boldsymbol{p}_1(x), \ldots, \boldsymbol{p}_{n-1}(x)] \tag{8}$$

The matrix $G(x)$ determines both the code rate and the error-correction capability of the CC, typically characterized by its free distance $d_{free}$.

The polynomial matrix $G(x)$ admits an equivalent infinite-dimensional scalar representation $G$, whose coefficient $k \times n$ matrices $\boldsymbol{g}_i$ correspond to the coefficients of $x^i$:

$$G = \begin{bmatrix} \boldsymbol{g}_0 & \boldsymbol{g}_1 & \boldsymbol{g}_2 & \cdots & \boldsymbol{g}_p & \mathbf{0} & \mathbf{0} & \mathbf{0} & \cdots \\ \mathbf{0} & \boldsymbol{g}_0 & \boldsymbol{g}_1 & \cdots & \boldsymbol{g}_{p-1} & \boldsymbol{g}_p & \mathbf{0} & \mathbf{0} & \cdots \\ \mathbf{0} & \mathbf{0} & \boldsymbol{g}_0 & \cdots & \boldsymbol{g}_{p-2} & \boldsymbol{g}_{p-1} & \boldsymbol{g}_p & \mathbf{0} & \cdots \\ \vdots & & & & & & & & \end{bmatrix} \tag{9}$$

For example, for $G(x) = [1+x+x^2, 1+x^2]$, the corresponding coefficient vectors are

$$\boldsymbol{g}_0 = [1\ 1], \boldsymbol{g}_1 = [1\ 0], \boldsymbol{g}_2 = [1\ 1].$$

A CC may also be *defined* by its $(n - k) \times n$ polynomial parity-check matrix $H(x)$ satisfying

$$G(x)\, H(x)^{\mathrm{T}} = \mathbf{0} \tag{10}$$

For rate-½ CCs, $H(x)$ is *obtained* simply by reversing the order of the generator polynomials. Like $G(x)$, $H(x)$ admits a scalar representation $H$, whose coefficients $(n - k) \times n$ matrices $\boldsymbol{h}_i$ correspond to the coefficients of $x^i$.

$$H = \begin{bmatrix} \boldsymbol{h}_0 & \mathbf{0} & \mathbf{0} & \cdots \\ \boldsymbol{h}_1 & \boldsymbol{h}_0 & \mathbf{0} & \\ \boldsymbol{h}_2 & \boldsymbol{h}_1 & \boldsymbol{h}_0 & \\ \vdots & \boldsymbol{h}_2 & \boldsymbol{h}_1 & \\ \boldsymbol{h}_{p-1} & \vdots & \boldsymbol{h}_2 & \\ \boldsymbol{h}_p & \boldsymbol{h}_{p-1} & \vdots & \\ \mathbf{0} & \boldsymbol{h}_p & \boldsymbol{h}_{p-1} & \\ \mathbf{0} & \mathbf{0} & \boldsymbol{h}_p & \\ \vdots & & & \end{bmatrix} \tag{11}$$

For simplicity, we focus on CCs of rate $1/n$ (i.e., $n - k = 1$). The proposed construction, however, is readily applicable to arbitrary CCs, including punctured codes. Each constituent polynomial $\boldsymbol{p}_i(x)$ is multiplied by a *high-memory polynomial* $\boldsymbol{q}(x)$ of degree $q$,

$$\boldsymbol{q}(x) = \sum_{j=0}^{q} b_j x^j, \quad b_j \in \mathbb{F}_2 \tag{12}$$

yielding a high-memory parity-check matrix

$$H'(x) = H(x)\boldsymbol{q}(x) = [\boldsymbol{p}_0(x)\boldsymbol{q}(x), \boldsymbol{p}_1(x)\boldsymbol{q}(x), \ldots, \boldsymbol{p}_{n-1}(x)\boldsymbol{q}(x)] \tag{13}$$

The proposed framework imposes no strict constraints on the choice of $\boldsymbol{q}(x)$. In practice, however, the parameters $p$ and $q$ are chosen such that

$$p + q > 200, \quad p \ll q$$

thereby providing a very large effective memory. The corresponding scalar representation $H'$ therefore exhibits substantially longer column run lengths and significantly higher density than the original parity-check matrix $H$

$$H' = \begin{bmatrix} \boldsymbol{h}_0 & \mathbf{0} & \mathbf{0} & \cdots \\ \boldsymbol{h}_1 & \boldsymbol{h}_0 & \mathbf{0} & \\ \boldsymbol{h}_2 & \boldsymbol{h}_1 & \boldsymbol{h}_0 & \\ \vdots & \boldsymbol{h}_2 & \boldsymbol{h}_1 & \\ \boldsymbol{h}_{p+q-1} & \vdots & \boldsymbol{h}_2 & \\ \boldsymbol{h}_{p+q} & \boldsymbol{h}_{p+q-1} & \vdots & \\ \mathbf{0} & \boldsymbol{h}_{p+q} & \boldsymbol{h}_{p+q-1} & \\ \mathbf{0} & \mathbf{0} & \boldsymbol{h}_{p+q} & \\ \vdots & & & \end{bmatrix} \tag{14}$$

The desired plaintext length $N$ determines the dimensions of a truncated matrix $H'$. Specifically, the number of columns is fixed at $N$, while the number of rows, denoted by $N - K$, depends on both the code rate and the overall memory length of the CC. For rate-$1/n$ CCs

$$N - K = N + p + q - \frac{N}{n}$$

Increasing the degree of the high-memory polynomial serves several complementary purposes within the proposed cryptographic construction. First, it extends the nonzero patterns of the resulting parity-check matrix, facilitating the generation of a dense, random-like public representation through subsequent masking and transformation operations. At the same time, the increased memory expands the syndrome and decoding state spaces, potentially raising the computational effort required for structural identification and unauthorized decoding. These properties contribute to the intended cryptographic resistance of the proposed framework.

For a CC with memory $m$, conventional Viterbi decoding is performed on a trellis containing $2^m$ states. By appending $m$ zero bits to the encoder input, the trellis can be terminated in a predetermined state. The proposed decryption method adopts a related graph-based principle, but operates in the syndrome domain. Specifically, recovering the plaintext is formulated as identifying the minimum-weight error sequence belonging to the coset specified by the received syndrome. This operation is carried out using a dedicated directed graph, termed a *syndrome trellis* [12–13].

As detailed in Section 4, the final $m$ syndrome bits determine the terminal state of the corresponding syndrome trellis. Because the graph depends on the particular syndrome, each coset is associated with its own trellis representation. Rather than storing these graphs in advance, the decoder constructs the required trellis dynamically, one section at a time, using the successive syndrome values. This approach avoids the impractical task of precomputing an enormous collection of syndrome-dependent graphs, whose number grows exponentially with the syndrome dimension.

The parity-check matrix defined in Equation (14) exhibits a characteristic shifted structure: each successive block of $n$ columns is obtained by displacing the preceding block downward by $n - k$ rows. Although multiplication by the high-memory polynomial increases the extent of the nonzero entries within each column, it does not completely eliminate the underlying regularity. In particular, the remaining zero regions preserve identifiable diagonal patterns that cannot be adequately concealed through column permutation alone.

To suppress these structural features, an additional masking matrix of dimensions $(N - K) \times N$ and rank $l$ is introduced. Its columns are independently selected from the linear span of a predefined collection of $l$ randomly generated binary vectors, each of length $N - K$. Denoting this collection by $\mathcal{L}$, the corresponding linear span is defined as follows:

$$\mathrm{LS}(\mathcal{L}) = \{\boldsymbol{l}_0, \boldsymbol{l}_1, \ldots, \boldsymbol{l}_{2^l-1}\} \tag{15}$$

where each $\boldsymbol{l}_i$ is a distinct linear combination of the vectors in $\mathcal{L}$, the masked parity-check matrix is

$$H' \oplus \widetilde{H}$$

where $\oplus$ denotes bitwise addition over $\mathbb{F}_2$. This operation destroys the original diagonal structure of $H'$, producing a dense random-like matrix. Since $H'$ has full rank, $\widetilde{H}$ may be chosen so that $H' \oplus \widetilde{H}$ also has full rank, enabling subsequent invertible transformations. The public key matrix $\widehat{H}$ is then defined as

$$\widehat{H} = S(H' \oplus \widetilde{H})P \tag{16}$$

where $S$ is a random nonsingular $(N - K) \times (N - K)$ matrix and $P$ is a random $N \times N$ permutation matrix. The matrix $S$ obscures the correspondence between error vectors (plaintexts) and syndromes (ciphertexts), while $P$ conceals the column positions. Consequently, the transformation from $H$ to $\widehat{H}$ combines reversible operations $\boldsymbol{q}(x)$, $S$ and $P$ with the random masking operation $\widetilde{H}$, yielding a dense random-like public matrix. We refer to $\widehat{H}$ as the High-Memory Masked Parity-Check **(**MPC) matrix.

To achieve reliable plaintext recovery in the presence of masking-induced syndrome perturbations, the proposed decryption procedure evaluates multiple candidate coset leaders and selects the one with the smallest Hamming weight. The underlying principle is that the correct candidate retains the low-weight characteristics of the original error vector, whereas the remaining candidates are expected to exhibit weight distributions resembling those of random coset leaders.

The plaintext error vector is generated by applying independent Bernoulli error injections to an initially all-zero binary sequence of length $N$, with each bit independently set to one with probability $\varepsilon$. This process yields

$$\mathrm{wt}(\boldsymbol{e}) \approx \varepsilon N \tag{17}$$

In contrast, a random coset leader $\tilde{\boldsymbol{e}}$ typically has Hamming weight

$$wt(\tilde{\boldsymbol{e}}) \approx \delta \tag{18}$$

where $\delta$ denotes the typical nearest-neighbor distance given by the Gilbert bound

$$E(\delta/N) \approx 1 - \frac{K}{N} \tag{19}$$

and $E(\cdot)$ denotes the binary entropy function. Incorrect masking-vector selections generally lead to cosets whose statistical properties resemble those of randomly selected cosets. Accordingly, the Hamming weights of their minimum-weight representatives are expected to concentrate around the typical coset-leader weight $\delta$ determined by the code parameters. Since

$$\varepsilon N << \delta$$

the probability that an incorrect candidate yields a minimum-weight representative with Hamming weight comparable to $\varepsilon N$ decreases exponentially with $N$, under the assumed random-coset model. The error-injection probability $\varepsilon$ is selected to provide a suitable trade-off between decryption reliability and cryptographic security. A key feature of this construction is the inherently random distribution of injected errors. Nevertheless, successful decryption cannot be guaranteed in every instance, as occasional concentrations of errors within localized portions of the sequence may exceed the correction capability of the underlying code. The probability of such decoding failures can be estimated analytically or numerically, enabling an appropriate choice of $\varepsilon$, as discussed in Section 7. The decoder presented in Section 4 employs minimum-Hamming-weight decoding, which is equivalent to maximum-likelihood decoding for independent binary errors with probability $\varepsilon < 0.5$, and therefore does not require prior knowledge of the actual number or positions of the injected errors.

Decryption failure may be eliminated by constraining the error injection process as follows: Partition the error vector into “windows” of length

$$w = n(p+1)$$

For a CC with free distance $d_{\text{free}}$, any two trellis paths that diverge and remerge within such a window differ in at least $d_{\text{free}}$ positions. Consequently, up to

$$t_i \leq \frac{d_{free} - 1}{2} \tag{20}$$

errors can be corrected reliably within the $i$-th window. The resulting error vector therefore has Hamming weight

$$\mathrm{wt}(\boldsymbol{e}) = \sum_{i=1}^{N/w} t_i \tag{21}$$

Under this constraint, correct decoding is guaranteed. Even so, the number of possible plaintexts remains astronomically large. Assuming, for simplicity, that $t_i$ is fixed for all windows. The total number of possible plaintexts is

$$\binom{w}{t_i}^{N/w}$$

For the CC parameters considered in Section 7, namely $w = 30$, $d_{\text{free}} = 20$ (hence 9 correctable errors per window), $t_i = 7$ and $N = 8200$

$$\binom{30}{7}^{273} \approx 2 \times 10^{1722}$$

This illustrates the vast plaintext space that remains available even when constraints are imposed on the error-injection process. Nevertheless, unrestricted random error generation is preferable from a security perspective, as introducing structured constraints on the plaintext may create exploitable patterns and potentially facilitate cryptanalytic attacks.

The public and private keys are therefore defined as follows:

**Public key:** $\{\widehat{H}, \varepsilon\}$
**Private key:** $\{S, P, H, \boldsymbol{q}(x), \widetilde{H}\}$

Decryption proceeds in several stages. First, the inverse transformation $S^{-1}$ is applied to the received syndrome. The masking introduced by $\widetilde{H}$ must then be removed; however, this operation is not fully reversible. Although this matrix is known to the legitimate recipient, its contribution to the syndrome depends on the unknown plaintext error vector. Consequently, the particular linear combination of masking vectors involved in encryption cannot be determined directly, introducing an ambiguity that must be resolved during decryption.

The subsequent stage removes the transformation imposed by the high-memory polynomial $\boldsymbol{q}(x)$, restoring the syndrome representation associated with the original parity-check matrix $H$, since efficient decoding relies on the underlying low-memory convolutional code rather than its high-memory counterpart $H'$. Accordingly, each candidate syndrome is first corrected for the masking contribution and then subjected to polynomial division by $\boldsymbol{q}(x)$ to reverse the high-memory transformation. The resulting syndromes are processed by an array of syndrome-trellis decoders, each identifying the minimum-weight error vector within its corresponding coset. The final candidate is selected by comparing the Hamming weights of all decoded vectors, after which the inverse permutation $P^{-1}$ is applied to reconstruct the original plaintext. The complete decryption algorithm is developed in Section 5.

## 3. ENCRYPTION BY SENDER

Assuming the sender possesses the public key, encryption proceeds as follows.

**Step 1 - Plaintext Generation:**
A random error vector

$$\boldsymbol{e} \in \mathbb{F}_2^N$$

is generated by independently flipping each bit of an all-zero sequence of length $N$ with probability $\varepsilon$.

**Step 2 – Syndrome Computation:**
The ciphertext, represented by the syndrome

$$\boldsymbol{s} \in \mathbb{F}_2^{N-K}$$

is computed as

$$\boldsymbol{s} = \widehat{H}\boldsymbol{e}^T. \tag{22}$$

**Step 3 - Transmission:**
The syndrome $\boldsymbol{s}$ is transmitted to the recipient.

In practical implementations, rare decoding failures can be identified using additional integrity checks, such as a cyclic redundancy check (CRC) incorporated during encryption or a consistency test comparing the Hamming weight of the recovered error vector with its expected statistical range, as discussed in Section 5. When a decoding failure is detected, the receiver may request retransmission.

## 4. CONSTRUCTION OF SYNDROME TRELLISES

We next present a systematic procedure for constructing a directed-graph representation of a convolutional-code coset. To clarify the underlying principles, we illustrate the construction using the example introduced in Section 2, with

$$H(x) = [1+x^2, 1+x+x^2]$$

The corresponding scalar parity-check matrix $H$, given by Equation (11), is

$$H = \begin{bmatrix} 11 & & & & \\ \mathbf{01} & 11 & & & \\ \mathbf{11} & 01 & 11 & \dots & \\ & 11 & 01 & & 11 \\ & & 11 & & 01 \\ & & & & 11 \end{bmatrix}$$

Let

$$\boldsymbol{s} = (s_0, s_1, s_2, \dots, s_{N-K-1})^{\mathrm{T}}$$

denote the syndrome vector, and let

$$\boldsymbol{e} = (e_0, e_1, e_2, \dots, e_{N-1})$$

denote the error vector. Each syndrome bit is obtained as the modulo-2 sum of the columns of $H$ corresponding to positions where $e_i = 1$. Suppose first that $s_0 = 0$. The two possible pairs of error bits that generate this syndrome bit are

$$(e_0, e_1) = 00 \text{ or } (e_0, e_1) = 11$$

These error pairs determine not only the syndrome bit $s_0$, but also contribute to the subsequent syndrome bits $s_1$ and $s_2$ through the corresponding submatrix

$$\tau = \begin{bmatrix} 01 \\ 11 \end{bmatrix}$$

shown in bold in $H$ above. We refer to the linear combinations of the columns of $\tau$ as the **states** of the syndrome trellis. For the pair $(e_0, e_1) = 00$, the resulting state is $[00]^{\mathrm{T}}$, whereas for $(e_0, e_1) = 11$, it is $[10]^{\mathrm{T}}$. Similarly, when $s_0 = 1$ the admissible error pairs become

$$(e_0, e_1) = 01 \text{ or } (e_0, e_1) = 10$$

yielding the states $[11]^{\mathrm{T}}$ and $[01]^{\mathrm{T}}$, respectively. Thus, the syndrome trellis has two possible initial configurations, depending on the value of the syndrome bit. For $s_0 = 0$, the trellis begins as

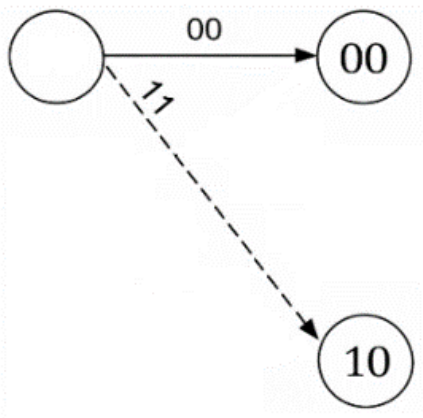

while for $s_0 = 1$ it begins as

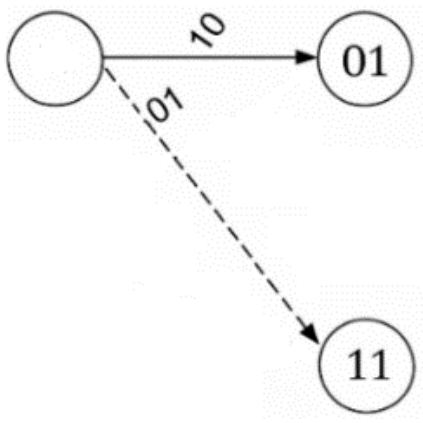

Consider now the *i*-th syndrome bit $s_i$. Its value depends not only on the corresponding pair of error bits $(e_{2i}, e_{2i+1})$, but also on the source state from which the trellis transition originates. The syndrome-trellis segments corresponding to $s_i = 0$ for each of the four possible source states, are shown in Fig. 1.

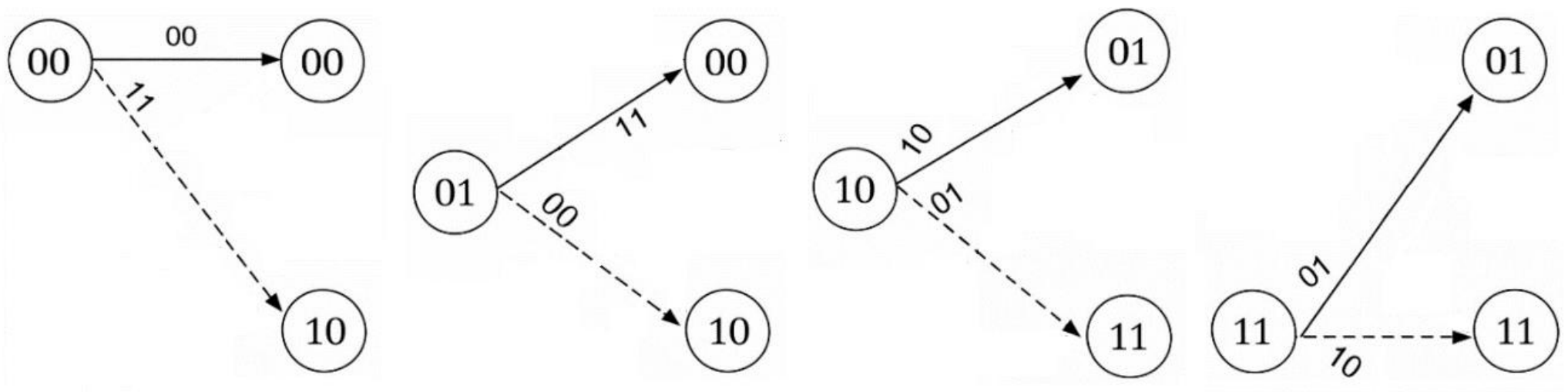

(a) (b) (c) (d)

Figure 1. Syndrome trellis segments corresponding to $s_i = 0$ and source states:
(a) $[00]^T$, (b) $[01]^T$, (c) $[10]^T$ and (d) $[11]^T$.

Similarly, the syndrome-trellis segments corresponding to $s_i = 1$, for each of the four possible source states, are shown in Fig. 2.

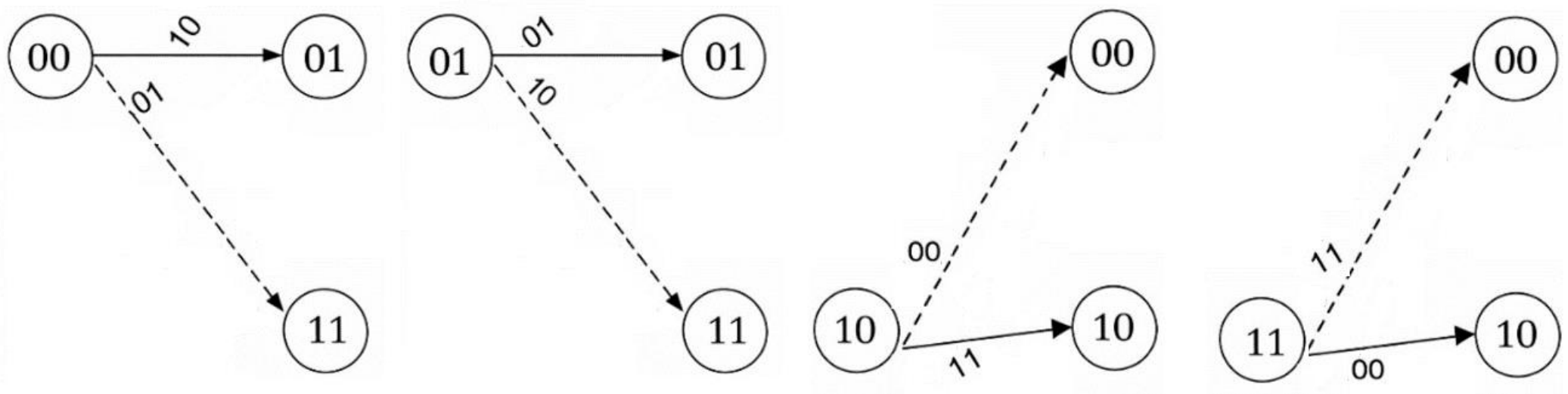

(a) (b) (c) (d)

Figure 2. Syndrome trellis segments corresponding to $s_i = 1$ and source states:
(a) $[00]^T$, (b) $[01]^T$, (c) $[10]^T$ and (d) $[11]^T$.

These segments define the two building blocks of the syndrome trellis: one corresponds to $s_i = 0$ and the other to $s_i = 1$, as illustrated in Fig. 3

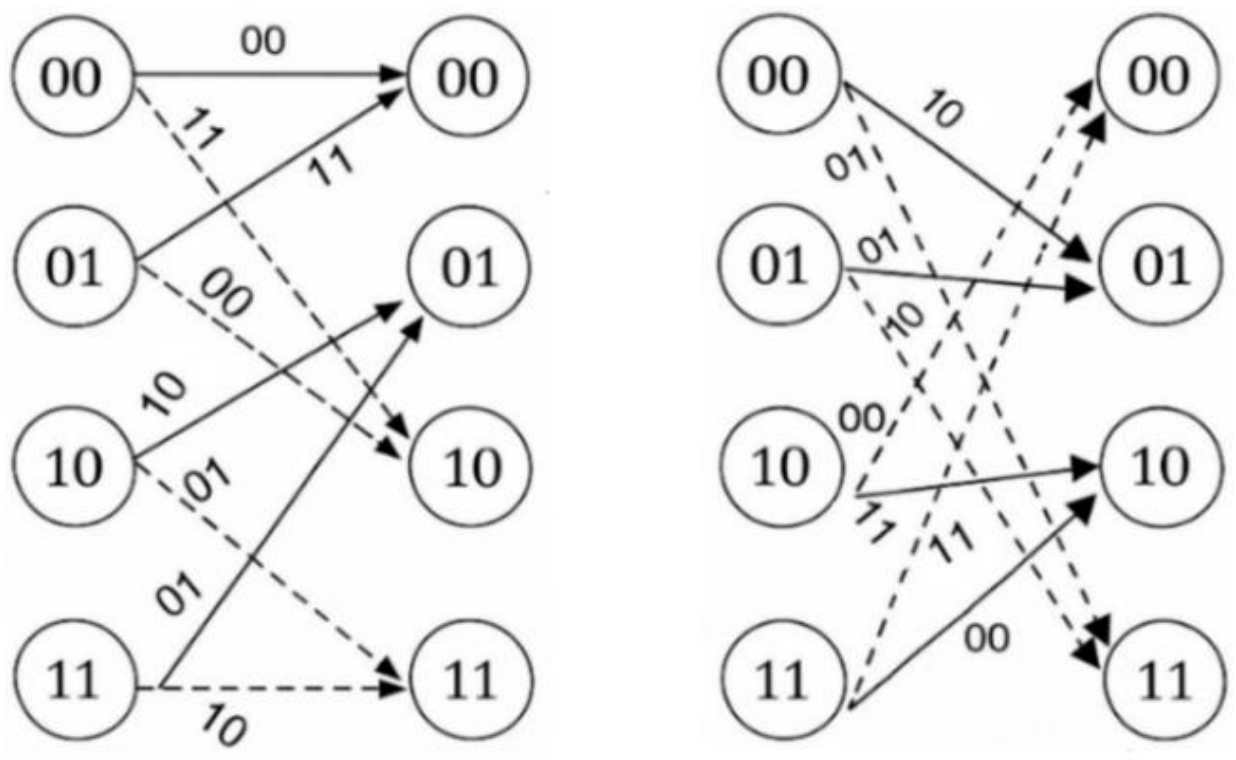

(a) (b)

Figure 3. Syndrome-trellis building blocks corresponding to: (a) $s_i = 0$, (b) $s_i = 1$.

Because the two building blocks operate on an identical state space, their corresponding states can be directly connected to form a continuous directed graph. By selecting and concatenating these blocks according to the successive syndrome values, a syndrome trellis can be constructed on demand for any coset of the underlying CC. Each trellis originates at the all-zero state, $[00 \ldots 0]^T$, and terminates at a uniquely specified state determined by the final $p$ syndrome bits. For the illustrative code considered here, $p = 2$.

### Branch Metrics of Syndrome Trellises:

Each directed edge is assigned a metric corresponding to the Hamming weight of its associated error-bit segment. In the present example, where each branch represents two error bits, the possible branch metrics are 0, 1, and 2.

### Maximum-Likelihood Decoding Using Syndrome Trellises

The decoding objective is to identify the path connecting the prescribed initial and terminal states with the smallest cumulative Hamming weight. This is accomplished through a Viterbi-type algorithm consisting of the following operations:

1. **Metric Initialization:** At the initial trellis section, assign a path metric of zero to the all-zero state, $[00 \ldots 0]^T$. All remaining states are initialized with infinite metrics, ensuring that only paths originating from the designated initial state are considered.
2. **Branch Metric Evaluation:** For every transition between adjacent trellis sections, determine the Hamming weight of the error-bit segment associated with that transition and use it as the branch metric.
3. **State Metric Update:** At each trellis section, calculate the cumulative metric for every candidate path entering a given state by adding its branch metric to the accumulated metric of the preceding state. The smallest resulting value is retained as the updated state metric.
4. **Survivor Path Selection:** For each state, preserve the incoming transition yielding the minimum accumulated metric, together with its predecessor state, while eliminating competing paths with larger metrics. The retained transitions define the survivor paths used for subsequent decoding.
5. **Traceback and Error Reconstruction:** Beginning at the uniquely determined terminal state, follow the stored survivor transitions backward through the trellis until reaching the initial state. The error-bit segments associated with the reconstructed path are then concatenated to obtain the minimum-Hamming-weight error vector $\hat{\boldsymbol{e}}$.

## 5. DECRYPTION BY THE RECIPIENT

The recipient possesses the public and private keys together with the received ciphertext:

$$\{H, \widetilde{H}, \widehat{H}, S, P, \boldsymbol{q}(x), \varepsilon, \boldsymbol{s}\}$$

Decryption proceeds as follows.

### Step 1 – Inversion of the Nonsingular transformation

The inverse transformation $S^{-1}$ is applied to the received syndrome

$$\tilde{\boldsymbol{s}} = S^{-1}\boldsymbol{s} \tag{23}$$

### Step 2 – Unmasking

The transformed syndrome can be written as

$$\tilde{\boldsymbol{s}} = (H' \oplus \widetilde{H})P\boldsymbol{e}^T = H'P\boldsymbol{e}^T \oplus \widetilde{H}P\boldsymbol{e}^T = H'P\boldsymbol{e}^T \oplus \boldsymbol{l}_i, \quad \boldsymbol{l}_i \in \text{LS}(\mathcal{L}) \tag{24}$$

Since $\widetilde{H}P$ has the same column span as $\widetilde{H}$, the masking contribution $\boldsymbol{l}_i$ belongs to $\text{LS}(\mathcal{L})$. Although $P$ and $\widetilde{H}$ are known to the recipient, the particular masking vector $\boldsymbol{l}_i$ is unknown and may assume any of the $2^l$ values in LS($\mathcal{L}$). Consequently, the set of candidate unmasked syndromes is

$$\mathfrak{D}' = \{\tilde{\boldsymbol{s}} \oplus \boldsymbol{l}_i | \; \boldsymbol{l}_i \in \text{LS}(\mathcal{L})\} \tag{25}$$

### Step 3 – Division by the High-Memory Polynomial

The memory of the CC is then reduced by dividing each candidate unmasked syndrome in $\mathfrak{D}'$ by the high-memory polynomial $\boldsymbol{q}(x)$, yielding the set of “low-memory” candidate syndromes

$$\mathfrak{D} = \{\frac{\tilde{\boldsymbol{s}} \oplus \boldsymbol{l}_i}{\boldsymbol{q}(\boldsymbol{x})} | \; \boldsymbol{l}_i \in \text{LS}(\mathcal{L})\} \tag{26}$$

If no transmission errors have occurred and the correct masking was removed at Step 2, the division by $\boldsymbol{q}(x)$ produces zero remainder.

### Step 4 – Parallel Syndrome-Trellis Decoding

The objective is to determine the most likely value of $P\boldsymbol{e}^T$ by decoding all members of $\mathfrak{D}$. Since each member of $\mathfrak{D}$ defines a distinct coset of the CC, it also defines a distinct syndrome trellis. Because

$$|\mathfrak{D}| = 2^l$$

all candidate trellises may be decoded in parallel. The estimated error vector $P\hat{\boldsymbol{e}}^T$ is then selected as the minimum-weight solution among the $2^l$ decoded candidates.

A key distinction exists between the candidate low-memory syndromes. If the correct masking vector was removed in Step 2, decoding yields an error vector satisfying

$$\text{wt}(P\hat{\boldsymbol{e}}^T) \approx \varepsilon N \tag{27}$$

In contrast, removing an incorrect masking vector effectively injects random errors into the syndrome, shifting the corresponding coset to an essentially arbitrary one. Consequently, the decoded error vectors $P\tilde{\boldsymbol{e}}^T$ associated with incorrect candidates typically exhibit substantially larger weight,

$$\text{wt}(P\tilde{\boldsymbol{e}}^T) \approx \delta \tag{28}$$

where $\delta$ is the typical nearest-neighbor distance defined by Equation (19). This separation in Hamming weight enables reliable identification of the correct plaintext.

### Step 5 - Plaintext Recovery

Since $P$ is a permutation matrix,

$$P^{-1} = P^T$$

The plaintext is therefore recovered as

$$\hat{\boldsymbol{e}}^T = P^T P \hat{\boldsymbol{e}}^T \tag{29}$$

If a CRC was appended to the plaintext during encryption, it is verified at this stage. If the CRC check fails, the next most likely decoded candidate is examined. The process continues until a valid plaintext is identified or all candidates have been exhausted, in which case retransmission may be requested.

The complete encryption and decryption procedures are summarized in the block diagram shown in Fig. 4.

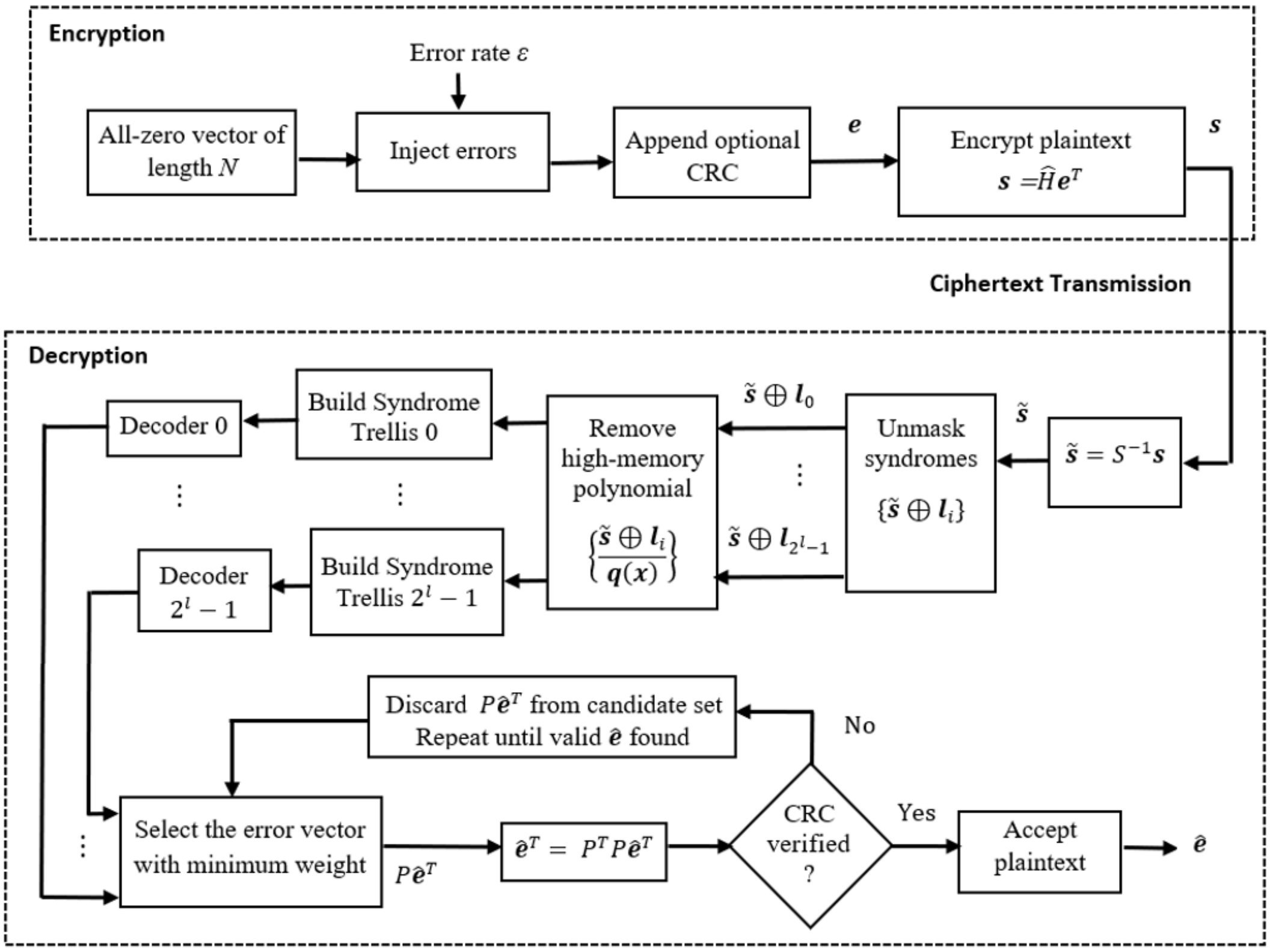

Figure 4. Encryption and decryption block diagram.

# 6. WORKED EXAMPLE

Consider the CC defined by

$$H(x) = [1+x^2, 1+x+x^2]$$

and select the high-memory polynomial

$$\boldsymbol{q}(x) = 1+x^3$$

The resulting high-memory parity-check matrix is

$$H'(x) = [1+x^2+x^3+x^5, 1+x+x^2+x^3+x^4+x^5]$$

Assume a plaintext of length 16, with no CRC appended. The corresponding finite-dimensional matrix $H'$ is of size 13×16

$$H' = \left[\begin{array}{cccccccccccccccc}
1 & 1 & 0 & 0 & 0 & 0 & 0 & 0 & 0 & 0 & 0 & 0 & 0 & 0 & 0 & 0 \\
0 & 1 & 1 & 1 & 0 & 0 & 0 & 0 & 0 & 0 & 0 & 0 & 0 & 0 & 0 & 0 \\
1 & 1 & 0 & 1 & 1 & 1 & 0 & 0 & 0 & 0 & 0 & 0 & 0 & 0 & 0 & 0 \\
1 & 1 & 1 & 1 & 0 & 1 & 1 & 1 & 0 & 0 & 0 & 0 & 0 & 0 & 0 & 0 \\
0 & 1 & 1 & 1 & 1 & 1 & 0 & 1 & 1 & 1 & 0 & 0 & 0 & 0 & 0 & 0 \\
1 & 1 & 0 & 1 & 1 & 1 & 1 & 1 & 0 & 1 & 1 & 1 & 0 & 0 & 0 & 0 \\
0 & 0 & 1 & 1 & 0 & 1 & 1 & 1 & 1 & 1 & 0 & 1 & 1 & 1 & 0 & 0 \\
0 & 0 & 0 & 0 & 1 & 1 & 0 & 1 & 1 & 1 & 1 & 1 & 0 & 1 & 1 & 1 \\
0 & 0 & 0 & 0 & 0 & 0 & 1 & 1 & 0 & 1 & 1 & 1 & 1 & 1 & 0 & 1 \\
0 & 0 & 0 & 0 & 0 & 0 & 0 & 0 & 1 & 1 & 0 & 1 & 1 & 1 & 1 & 1 \\
0 & 0 & 0 & 0 & 0 & 0 & 0 & 0 & 0 & 0 & 1 & 1 & 0 & 1 & 1 & 1 \\
0 & 0 & 0 & 0 & 0 & 0 & 0 & 0 & 0 & 0 & 0 & 0 & 1 & 1 & 0 & 1 \\
0 & 0 & 0 & 0 & 0 & 0 & 0 & 0 & 0 & 0 & 0 & 0 & 0 & 0 & 1 & 1
\end{array}\right]$$

We now construct the masking matrix $\widetilde{H}$ by selecting its columns randomly from the linear span LS($\mathcal{L}$), where $\mathcal{L}$ is a set of $l$ random vectors of length 13. Although $\mathcal{L}$ may contain arbitrary random vectors of length 13, for simplicity we choose two alternating patterns with Hamming weight approximately equal to $(N-K)/2$, thereby ensuring statistical balance:

$$\mathcal{L} = \{(1010101010101)^{\mathrm{T}}, (0101010101010)^{\mathrm{T}}\}$$

The corresponding linear span is therefore

$$\mathrm{LS}(\mathcal{L}) = \{\mathbf{0}^{\mathrm{T}}, (0101010101010)^{\mathrm{T}}, (1010101010101)^{\mathrm{T}}, \mathbf{1}^{\mathrm{T}}\}$$

where $\mathbf{0}$ and $\mathbf{1}$ denote the all-zero and all-one vectors, respectively. A dense masking matrix $\widetilde{H}$ is then formed by selecting each of its columns independently from $\mathrm{LS}(\mathcal{L})$

$$\widetilde{H} = \left[\begin{array}{cccccccccccccccc}
1 & 0 & 0 & 1 & 1 & 1 & 0 & 0 & 1 & 0 & 0 & 1 & 1 & 1 & 0 & 1 \\
0 & 1 & 0 & 1 & 0 & 0 & 1 & 1 & 0 & 1 & 1 & 0 & 0 & 0 & 1 & 0 \\
1 & 0 & 0 & 1 & 1 & 1 & 0 & 0 & 1 & 0 & 0 & 1 & 1 & 1 & 0 & 1 \\
0 & 1 & 0 & 1 & 0 & 0 & 1 & 1 & 0 & 1 & 1 & 0 & 0 & 0 & 1 & 0 \\
1 & 0 & 0 & 1 & 1 & 1 & 0 & 0 & 1 & 0 & 0 & 1 & 1 & 1 & 0 & 1 \\
0 & 1 & 0 & 1 & 0 & 0 & 1 & 1 & 0 & 1 & 1 & 0 & 0 & 0 & 1 & 0 \\
1 & 0 & 0 & 1 & 1 & 1 & 0 & 0 & 1 & 0 & 0 & 1 & 1 & 1 & 0 & 1 \\
0 & 1 & 0 & 1 & 0 & 0 & 1 & 1 & 0 & 1 & 1 & 0 & 0 & 0 & 1 & 0 \\
1 & 0 & 0 & 1 & 1 & 1 & 0 & 0 & 1 & 0 & 0 & 1 & 1 & 1 & 0 & 1 \\
0 & 1 & 0 & 1 & 0 & 0 & 1 & 1 & 0 & 1 & 1 & 0 & 0 & 0 & 1 & 0 \\
1 & 0 & 0 & 1 & 1 & 1 & 0 & 0 & 1 & 0 & 0 & 1 & 1 & 1 & 0 & 1 \\
0 & 1 & 0 & 1 & 0 & 0 & 1 & 1 & 0 & 1 & 1 & 0 & 0 & 0 & 1 & 0 \\
1 & 0 & 0 & 1 & 1 & 1 & 0 & 0 & 1 & 0 & 0 & 1 & 1 & 1 & 0 & 1
\end{array}\right].$$

The masked parity-check matrix is obtained as

$$H' \oplus \widetilde{H} = \left[\begin{array}{cccccccccccccccc}
0 & 1 & 0 & 1 & 1 & 1 & 0 & 0 & 1 & 0 & 0 & 1 & 1 & 1 & 0 & 1 \\
0 & 0 & 1 & 0 & 0 & 0 & 1 & 1 & 0 & 1 & 1 & 0 & 0 & 0 & 1 & 0 \\
0 & 1 & 0 & 0 & 0 & 0 & 0 & 0 & 1 & 0 & 0 & 1 & 1 & 1 & 0 & 1 \\
1 & 0 & 1 & 0 & 0 & 1 & 0 & 0 & 0 & 1 & 1 & 0 & 0 & 0 & 1 & 0 \\
1 & 1 & 1 & 0 & 0 & 0 & 0 & 1 & 0 & 1 & 0 & 1 & 1 & 1 & 0 & 1 \\
1 & 0 & 0 & 0 & 1 & 1 & 0 & 0 & 0 & 0 & 0 & 1 & 0 & 0 & 1 & 0 \\
1 & 0 & 1 & 0 & 1 & 0 & 1 & 1 & 0 & 1 & 0 & 0 & 0 & 0 & 0 & 1 \\
0 & 1 & 0 & 1 & 1 & 1 & 1 & 0 & 1 & 0 & 0 & 1 & 0 & 1 & 0 & 1 \\
1 & 0 & 0 & 1 & 1 & 1 & 1 & 1 & 1 & 1 & 1 & 0 & 0 & 0 & 0 & 0 \\
0 & 1 & 0 & 1 & 0 & 0 & 1 & 1 & 1 & 0 & 1 & 1 & 1 & 1 & 0 & 1 \\
1 & 0 & 0 & 1 & 1 & 1 & 0 & 0 & 1 & 0 & 1 & 0 & 1 & 0 & 1 & 0 \\
0 & 1 & 0 & 1 & 0 & 0 & 1 & 1 & 0 & 1 & 1 & 0 & 1 & 1 & 1 & 1 \\
1 & 0 & 0 & 1 & 1 & 1 & 0 & 0 & 1 & 0 & 0 & 1 & 1 & 1 & 1 & 0
\end{array}\right].$$

The resulting matrix is dense, with approximately half of its entries equal to 1, while the row and column weights are concentrated around $(N-K)/2$ and $N/2$, respectively. Consequently, the original diagonal structure of $H$ is effectively concealed. Next, a random column permutation is applied using a $16 \times 16$ permutation matrix $P$

$$P = \left[\begin{array}{cccccccccccccccc}
0 & 0 & 0 & 0 & 0 & 0 & 0 & 0 & 0 & 0 & 0 & 0 & 0 & 1 & 0 & 0 \\
0 & 0 & 0 & 0 & 0 & 0 & 0 & 0 & 0 & 0 & 0 & 0 & 0 & 0 & 1 & 0 \\
0 & 0 & 0 & 0 & 0 & 0 & 0 & 0 & 1 & 0 & 0 & 0 & 0 & 0 & 0 & 0 \\
0 & 0 & 0 & 0 & 0 & 0 & 0 & 1 & 0 & 0 & 0 & 0 & 0 & 0 & 0 & 0 \\
0 & 0 & 0 & 0 & 0 & 0 & 0 & 0 & 0 & 1 & 0 & 0 & 0 & 0 & 0 & 0 \\
0 & 0 & 0 & 0 & 0 & 0 & 0 & 0 & 0 & 0 & 1 & 0 & 0 & 0 & 0 & 0 \\
1 & 0 & 0 & 0 & 0 & 0 & 0 & 0 & 0 & 0 & 0 & 0 & 0 & 0 & 0 & 0 \\
0 & 0 & 0 & 1 & 0 & 0 & 0 & 0 & 0 & 0 & 0 & 0 & 0 & 0 & 0 & 0 \\
0 & 0 & 0 & 0 & 0 & 0 & 0 & 0 & 0 & 0 & 0 & 1 & 0 & 0 & 0 & 0 \\
0 & 0 & 1 & 0 & 0 & 0 & 0 & 0 & 0 & 0 & 0 & 0 & 0 & 0 & 0 & 0 \\
0 & 0 & 0 & 0 & 1 & 0 & 0 & 0 & 0 & 0 & 0 & 0 & 0 & 0 & 0 & 0 \\
0 & 0 & 0 & 0 & 0 & 1 & 0 & 0 & 0 & 0 & 0 & 0 & 0 & 0 & 0 & 0 \\
0 & 1 & 0 & 0 & 0 & 0 & 0 & 0 & 0 & 0 & 0 & 0 & 0 & 0 & 0 & 0 \\
0 & 0 & 0 & 0 & 0 & 0 & 0 & 0 & 0 & 0 & 0 & 0 & 1 & 0 & 0 & 0 \\
0 & 0 & 0 & 0 & 0 & 0 & 1 & 0 & 0 & 0 & 0 & 0 & 0 & 0 & 0 & 0 \\
0 & 0 & 0 & 0 & 0 & 0 & 0 & 0 & 0 & 0 & 0 & 0 & 0 & 0 & 0 & 1
\end{array}\right]$$

Applying this permutation to the masked matrix produces

$$(H' \oplus \widetilde{H})P = \begin{bmatrix}
0\ 1\ 0\ 0\ 0\ 1\ 0\ 1\ 0\ 1\ 1\ 1\ 1\ 0\ 1\ 1 \\
1\ 0\ 1\ 1\ 1\ 0\ 1\ 0\ 1\ 0\ 0\ 0\ 0\ 0\ 0\ 0 \\
0\ 1\ 0\ 0\ 0\ 1\ 0\ 0\ 0\ 0\ 0\ 1\ 1\ 0\ 1\ 1 \\
0\ 0\ 1\ 0\ 1\ 0\ 1\ 0\ 1\ 0\ 1\ 0\ 0\ 1\ 0\ 0 \\
0\ 1\ 1\ 1\ 0\ 1\ 0\ 0\ 1\ 0\ 0\ 0\ 1\ 1\ 1\ 1 \\
0\ 0\ 0\ 0\ 0\ 1\ 1\ 0\ 0\ 1\ 1\ 0\ 0\ 1\ 0\ 0 \\
1\ 0\ 1\ 1\ 0\ 0\ 0\ 0\ 1\ 1\ 0\ 0\ 0\ 1\ 0\ 1 \\
1\ 0\ 0\ 0\ 0\ 1\ 0\ 1\ 0\ 1\ 1\ 1\ 1\ 0\ 1\ 1 \\
1\ 0\ 1\ 1\ 1\ 0\ 0\ 1\ 0\ 1\ 1\ 1\ 0\ 1\ 0\ 0 \\
1\ 1\ 0\ 1\ 1\ 1\ 0\ 1\ 0\ 0\ 0\ 1\ 1\ 0\ 1\ 1 \\
0\ 1\ 0\ 0\ 1\ 0\ 1\ 1\ 0\ 1\ 1\ 1\ 0\ 1\ 0\ 0 \\
1\ 1\ 1\ 1\ 1\ 0\ 1\ 1\ 0\ 0\ 0\ 0\ 1\ 0\ 1\ 1 \\
0\ 1\ 0\ 0\ 0\ 1\ 1\ 1\ 0\ 1\ 1\ 1\ 1\ 1\ 0\ 0
\end{bmatrix}$$

The permutation destroys the remaining positional ordering of the columns, further concealing the original convolutional structure. We then select a nonsingular matrix $S$, together with its inverse $S^{-1}$

$$S = \begin{bmatrix}
1\ 1\ 0\ 0\ 0\ 0\ 0\ 0\ 0\ 0\ 0\ 0\ 0 \\
0\ 1\ 1\ 0\ 0\ 0\ 0\ 0\ 0\ 0\ 0\ 0\ 0 \\
0\ 0\ 1\ 1\ 0\ 0\ 0\ 0\ 0\ 0\ 0\ 0\ 0 \\
0\ 0\ 0\ 1\ 1\ 0\ 0\ 0\ 0\ 0\ 0\ 0\ 0 \\
0\ 0\ 0\ 0\ 1\ 1\ 0\ 0\ 0\ 0\ 0\ 0\ 0 \\
0\ 0\ 0\ 0\ 0\ 1\ 1\ 0\ 0\ 0\ 0\ 0\ 0 \\
0\ 0\ 0\ 0\ 0\ 0\ 1\ 1\ 0\ 0\ 0\ 0\ 0 \\
0\ 0\ 0\ 0\ 0\ 0\ 0\ 1\ 1\ 0\ 0\ 0\ 0 \\
0\ 0\ 0\ 0\ 0\ 0\ 0\ 0\ 1\ 1\ 0\ 0\ 0 \\
0\ 0\ 0\ 0\ 0\ 0\ 0\ 0\ 0\ 1\ 1\ 0\ 0 \\
0\ 0\ 0\ 0\ 0\ 0\ 0\ 0\ 0\ 0\ 1\ 1\ 0 \\
0\ 0\ 0\ 0\ 0\ 0\ 0\ 0\ 0\ 0\ 0\ 1\ 1 \\
0\ 0\ 0\ 0\ 0\ 0\ 0\ 0\ 0\ 0\ 0\ 0\ 1
\end{bmatrix}, \quad S^{-1} = \begin{bmatrix}
1\ 1\ 1\ 1\ 1\ 1\ 1\ 1\ 1\ 1\ 1\ 1\ 1 \\
0\ 1\ 1\ 1\ 1\ 1\ 1\ 1\ 1\ 1\ 1\ 1\ 1 \\
0\ 0\ 1\ 1\ 1\ 1\ 1\ 1\ 1\ 1\ 1\ 1\ 1 \\
0\ 0\ 0\ 1\ 1\ 1\ 1\ 1\ 1\ 1\ 1\ 1\ 1 \\
0\ 0\ 0\ 0\ 1\ 1\ 1\ 1\ 1\ 1\ 1\ 1\ 1 \\
0\ 0\ 0\ 0\ 0\ 1\ 1\ 1\ 1\ 1\ 1\ 1\ 1 \\
0\ 0\ 0\ 0\ 0\ 0\ 1\ 1\ 1\ 1\ 1\ 1\ 1 \\
0\ 0\ 0\ 0\ 0\ 0\ 0\ 1\ 1\ 1\ 1\ 1\ 1 \\
0\ 0\ 0\ 0\ 0\ 0\ 0\ 0\ 1\ 1\ 1\ 1\ 1 \\
0\ 0\ 0\ 0\ 0\ 0\ 0\ 0\ 0\ 1\ 1\ 1\ 1 \\
0\ 0\ 0\ 0\ 0\ 0\ 0\ 0\ 0\ 0\ 1\ 1\ 1 \\
0\ 0\ 0\ 0\ 0\ 0\ 0\ 0\ 0\ 0\ 0\ 1\ 1 \\
0\ 0\ 0\ 0\ 0\ 0\ 0\ 0\ 0\ 0\ 0\ 0\ 1
\end{bmatrix}$$

and construct the final public matrix

$$\widehat{H} = S(H' \oplus \widetilde{H})P = \begin{bmatrix}
1\ 1\ 1\ 1\ 1\ 1\ 1\ 1\ 1\ 1\ 1\ 1\ 1\ 0\ 1\ 1 \\
1\ 1\ 1\ 1\ 1\ 1\ 1\ 0\ 1\ 0\ 0\ 1\ 1\ 0\ 1\ 1 \\
0\ 1\ 1\ 0\ 1\ 0\ 0\ 0\ 1\ 0\ 1\ 1\ 1\ 1\ 1\ 1 \\
0\ 1\ 0\ 1\ 1\ 1\ 1\ 0\ 0\ 0\ 1\ 0\ 1\ 0\ 1\ 1 \\
0\ 1\ 1\ 1\ 0\ 0\ 1\ 0\ 1\ 1\ 1\ 0\ 1\ 0\ 1\ 1 \\
1\ 0\ 1\ 1\ 0\ 1\ 1\ 0\ 1\ 0\ 1\ 0\ 0\ 0\ 0\ 1 \\
0\ 0\ 1\ 1\ 0\ 1\ 0\ 1\ 1\ 0\ 1\ 1\ 1\ 1\ 1\ 0 \\
0\ 0\ 1\ 1\ 1\ 1\ 0\ 0\ 0\ 0\ 0\ 0\ 1\ 1\ 1\ 1 \\
0\ 1\ 1\ 0\ 0\ 1\ 0\ 0\ 0\ 1\ 1\ 0\ 1\ 1\ 1\ 1 \\
1\ 0\ 0\ 1\ 0\ 1\ 1\ 0\ 0\ 1\ 1\ 0\ 1\ 1\ 1\ 1 \\
1\ 0\ 1\ 1\ 0\ 0\ 0\ 0\ 0\ 1\ 1\ 1\ 1\ 1\ 1\ 1 \\
1\ 0\ 1\ 1\ 1\ 1\ 0\ 0\ 0\ 1\ 1\ 1\ 0\ 1\ 1\ 1 \\
0\ 1\ 0\ 0\ 0\ 1\ 1\ 1\ 0\ 1\ 1\ 1\ 1\ 1\ 0\ 0
\end{bmatrix}$$

The resulting matrix $\widehat{H}$ is dense and exhibits strong random-like statistical properties, with no visible diagonal or convolutional structure remaining. Since $S$ is nonsingular and $P$ is a permutation matrix, both transformations preserve matrix rank. Consequently, if $H \oplus \widetilde{H}$ has full rank, then the public matrix $\widehat{H}$ also has full rank.

**Encryption**:

Consider the plaintext error vector

$$\boldsymbol{e} = [0\ 0\ 0\ 0\ 0\ 0\ 0\ 1\ 0\ 0\ 0\ 0\ 0\ 0\ 0\ 0]$$

which is a unique coset leader due to its low weight and error distribution. The ciphertext syndrome is computed as

$$\boldsymbol{s} = \widehat{H}\boldsymbol{e}^T = [1\ 0\ 0\ 0\ 0\ 0\ 1\ 0\ 0\ 0\ 0\ 0\ 1]^{\mathrm{T}}.$$

## Decryption:

### Step 1 - Inverse Row Operations

Apply the inverse row transformation to the received syndrome:

$$\tilde{\boldsymbol{s}} = S^{-1}\boldsymbol{s} = [1\ 0\ 0\ 0\ 0\ 0\ 0\ 1\ 1\ 1\ 1\ 1\ 1]^{\mathrm{T}}$$

### Step 2 - Unmasking

For the selected $\mathrm{LS}(\mathcal{L})$, the set $\mathfrak{D}'$ of candidate unmasked syndromes is

$$\begin{gathered}
\mathfrak{D}' = \{[1\ 0\ 0\ 0\ 0\ 0\ 0\ 1\ 1\ 1\ 1\ 1\ 1]^{\mathrm{T}}, \\
[1\ 1\ 0\ 1\ 0\ 1\ 0\ 0\ 1\ 0\ 1\ 0\ 1]^{\mathrm{T}}, \\
[0\ 0\ 1\ 0\ 1\ 0\ 1\ 1\ 0\ 1\ 0\ 1\ 0]^{\mathrm{T}}, \\
[0\ 1\ 1\ 1\ 1\ 1\ 1\ 0\ 0\ 0\ 0\ 0\ 0]^{\mathrm{T}}\}
\end{gathered}$$

### Step 3 – Division by $\boldsymbol{q}(x)$

The set $\mathfrak{D}$ of low-memory candidate syndromes is obtained by dividing each member of $\mathfrak{D}'$ by $\boldsymbol{q}(x) = 1+x^3$. This yields four low-memory candidate syndromes, of which only one is guaranteed to be exactly divisible by $\boldsymbol{q}(x)$.

$$\begin{aligned}
\boldsymbol{s}_{\mathbf{0}} &= [0\ 0\ 0\ 0\ 0\ 0\ 0\ 1\ 1\ 1]^{\mathrm{T}}, \text{ remainder 1,} \\
\boldsymbol{s}_{\mathbf{1}} &= [0\ 1\ 0\ 1\ 1\ 1\ 1\ 1\ 0\ 1]^{\mathrm{T}}, \text{ remainder 1,} \\
\boldsymbol{s}_{\mathbf{2}} &= [0\ 0\ 1\ 0\ 1\ 1\ 1\ 0\ 1\ 0]^{\mathrm{T}}, \\
\boldsymbol{s}_{\mathbf{3}} &= [0\ 1\ 1\ 1\ 0\ 0\ 0\ 0\ 0\ 0]^{\mathrm{T}}.
\end{aligned}$$

Thus, not all divisions yield zero remainder. Assuming no transmission errors have occurred, only candidates with zero remainder are consistent with exact division by $\boldsymbol{q}(x)$ and may therefore be retained for syndrome-trellis decoding. In the general case, however, all candidates must be considered, since transmission errors may perturb the syndrome and produce nonzero remainders even for the correct masking vector.

### Step 4 - Parallel Syndrome-Trellis Decoding

The candidate syndrome trellises are decoded in parallel to determine the most likely error vector $P\hat{\boldsymbol{e}}^T$. In this example, the CC has a free distance $d_{free} = 5$, allowing reliable correction of up to two errors within a sliding window of six bits. If three or more errors occur within a window, decoding may fail. The syndrome trellises corresponding to $\boldsymbol{s}_{\mathbf{0}}$, $\boldsymbol{s}_{\mathbf{1}}$, $\boldsymbol{s}_{\mathbf{2}}$, and $\boldsymbol{s}_{\mathbf{3}}$ are illustrated in Fig. 5. Since $p = 2$, the final two syndrome bits uniquely determine the terminal state of the syndrome trellis. Fig. 6 shows the trellis of Fig. 5 for

$$\boldsymbol{s}_{\mathbf{3}} = [0\ 1\ 1\ 1\ 0\ 0\ 0\ 0\ 0\ 0]^{\mathrm{T}}$$

after enforcing unique initial and terminal states. The highlighted path corresponds to the minimum-weight path, yielding

$$P\hat{\boldsymbol{e}}^T = [0\ 0\ 0\ 1\ 0\ 0\ 0\ 0\ 0\ 0\ 0\ 0\ 0\ 0\ 0\ 0]^{\mathrm{T}}$$

The selected path has Hamming weight 1. By contrast, the minimum-weight paths in all remaining candidate syndrome trellises have weights greater than 1.

### Step 5 - Plaintext Recovery

The plaintext is recovered by applying the inverse permutation:

$$\hat{\boldsymbol{e}}^T = P^T P\hat{\boldsymbol{e}}^T = [0\ 0\ 0\ 0\ 0\ 0\ 0\ 1\ 0\ 0\ 0\ 0\ 0\ 0\ 0\ 0]^{\mathrm{T}}$$

The recovered vector matches the original plaintext.

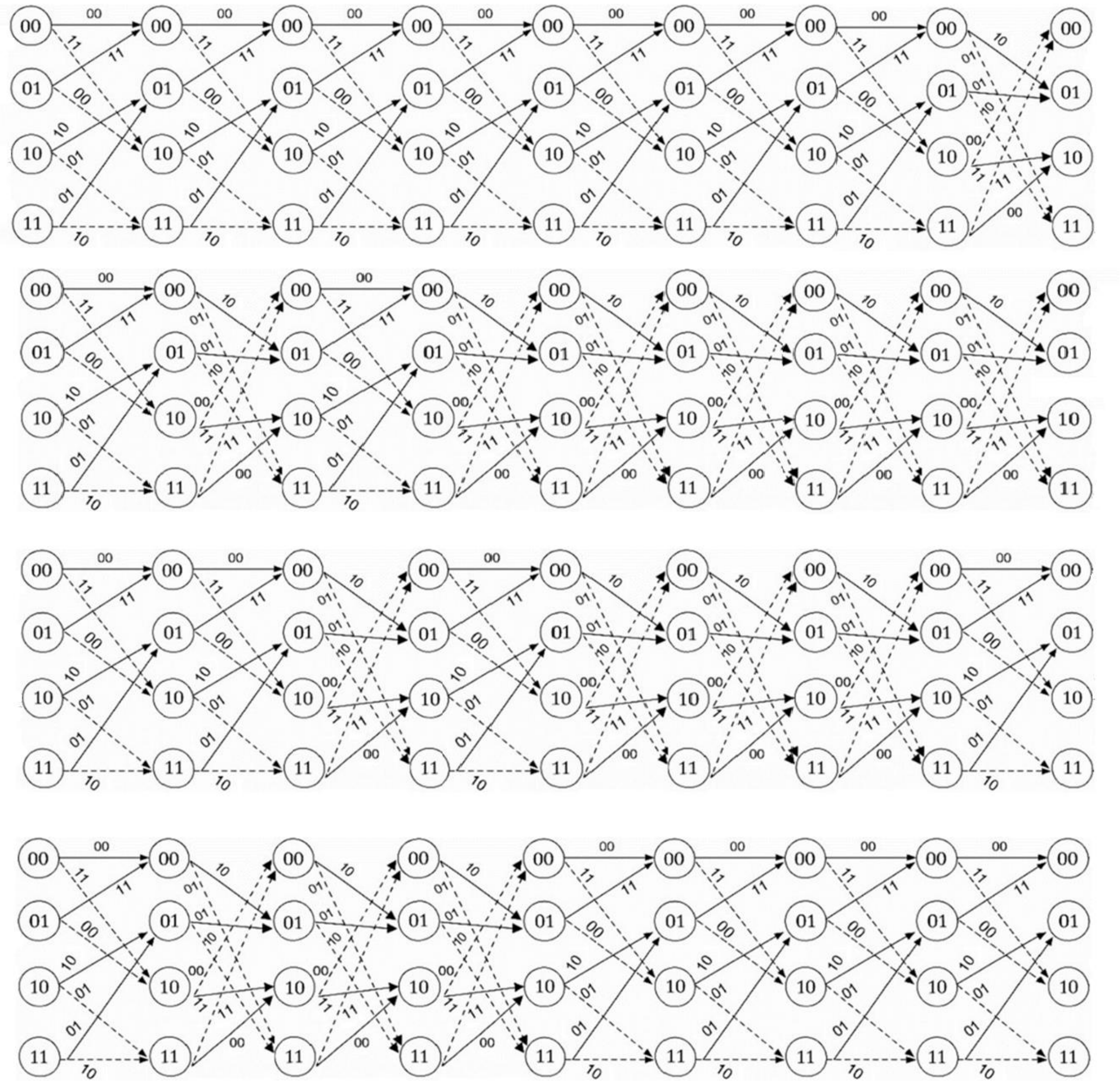

Figure 5. Syndrome trellises corresponding to the four candidate syndromes; $\boldsymbol{s}_{\mathbf{0}}$ (top) , $\boldsymbol{s}_{\mathbf{1}}$, $\boldsymbol{s}_{\mathbf{2}}$, and $\boldsymbol{s}_{\mathbf{3}}$ (bottom), respectively

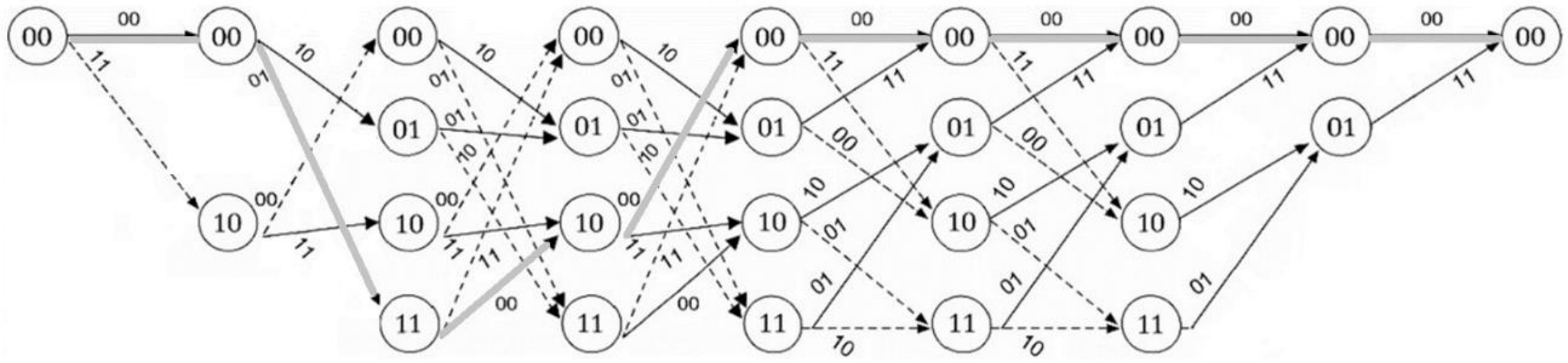

Figure 6. Minimum-weight path through the syndrome trellis of Fig. 5

## 7. CRYPTANALYSIS RESISTANCE AND PERFORMANCE EVALUATION

The security analysis considers a passive adversary with complete access to the public key $\widehat{H}$, the encryption procedure, and all publicly specified system parameters, but without knowledge of the private key. The adversary is assumed to intercept the transmitted syndrome $\boldsymbol{s}$ and may pursue either of two primary objectives: reconstructing the original plaintext error vector $\boldsymbol{e}$ or identifying the concealed algebraic structure underlying the public parity-check matrix $\widehat{H}$.

Recovering the plaintext directly from the intercepted syndrome requires solving an underdetermined system of binary linear equations. Although numerous error vectors satisfy the syndrome constraints, identifying the particular low-weight vector selected during encryption constitutes a computationally challenging decoding problem. The difficulty arises not from the linear system itself, but from the additional requirement that the recovered vector possess the prescribed low-weight characteristics.

The security evaluation is based on the assumption that, for suitably selected parameters, the proposed public parity-check matrix is computationally indistinguishable from a uniformly sampled random binary parity-check matrix of corresponding dimensions and rank. This property has not been established through a formal security reduction and must therefore be regarded as a cryptographic assumption rather than a proven characteristic of the construction. Subject to this assumption, and in the absence of more efficient attacks exploiting the concealed convolutional structure, the principal potential attack strategies can be classified into three categories:

1. **Plaintext-recovery attacks:** These attacks seek to reconstruct the transmitted low-weight error vector directly from the public parity-check matrix and the intercepted syndrome. Their computational complexity depends on the code dimensions, the error weight, and the decoding algorithm employed. In the proposed construction, the error weight is a random variable governed by the publicly specified injection probability $\varepsilon$, rather than a fixed predetermined value.
2. **Structural key-recovery attacks:** These methods attempt to identify the hidden CC representation by H or recover equivalent secret transformations from the public parity-check matrix. Successful structural recovery could potentially reveal a more efficient decoding procedure than generic syndrome decoding, thereby compromising the intended security advantage.
3. **Statistical and algebraic distinguishing attacks:** These attacks investigate whether the public parity-check matrix exhibits detectable properties that distinguish it from a random binary matrix of equivalent dimensions. Such distinguishers may expose residual structure and, in some cases, provide a starting point for more advanced cryptanalytic techniques.

The proposed framework incorporates three complementary transformations intended to suppress recognizable properties of the underlying convolutional code:

- **High-memory expansion and dense masking:** Multiplication by a high-degree polynomial increases the effective memory and extends the nonzero patterns of the parity-check representation. An additional masking matrix is subsequently introduced to obscure the remaining structural regularities. Its columns are generated from combinations of random binary vectors and are designed to exhibit approximately balanced bit distributions, with expected Hamming weights approaching half their length under suitable sampling conditions.
- **Invertible row transformations:** A randomly selected nonsingular matrix transforms the masked parity-check matrix through invertible linear combinations of its rows. This operation changes the syndrome representation while preserving the underlying linear constraints up to an invertible transformation, making the original parity-check basis more difficult to identify.
- **Random coordinate permutation**: A secret permutation matrix rearranges the columns of the transformed parity-check matrix, concealing the original coordinate ordering and disrupting positional patterns associated with the convolutional-code structure.

Together, these operations are intended to produce a dense public matrix with no observable information about the underlying code construction. Additional statistical analysis of related random full-rank $(N, K)$ convolutional-code matrices is presented in [8]. Nevertheless, demonstrating random-like statistical properties does not, by itself, establish computational indistinguishability or exclude the existence of specialized structural attacks.

Although the transmitted ciphertext is a syndrome rather than a codeword corrupted by explicitly added noise, recovering the plaintext remains a low-weight syndrome decoding problem. The general computational syndrome decoding problem is NP-hard, providing the theoretical foundation for the security of many code-based cryptographic constructions. However, this worst-case complexity result does not independently establish the security of a particular structured code family or parameter selection.

Information-set decoding (ISD) algorithms constitute an important class of generic attacks against code-based cryptosystems. Bernstein [17] investigated the application of quantum algorithms to ISD, demonstrating potential reductions in attack complexity relative to classical approaches. Since the underlying decoding problem can be formulated using either generator or parity-check matrices, the corresponding generic attack principles are applicable to both McEliece-type and Niederreiter-type constructions.

Accordingly, under the assumption that the public matrix does not expose exploitable structural information, the resistance of the proposed cryptosystem to generic decoding attacks can be estimated using established classical and quantum ISD complexity models. These estimates are evaluated using the effective code dimensions and error-weight parameters of the public parity-check matrix, as developed in the following analysis.

In the proposed framework, given a finite-dimensional masked parity-check matrix $\widehat{H}$ and a syndrome $\boldsymbol{s}$, and assuming that exactly $\varepsilon N$ errors occurred, the attacker must recover an error vector $\boldsymbol{e}$ satisfying

$$\widehat{H}\boldsymbol{e}^T = \boldsymbol{s}, \quad \text{wt}(\boldsymbol{e}) = \varepsilon N \tag{30}$$

The cryptanalytic complexity is estimated using the best-known ISD algorithms, including those of Prange, Lee–Brickell, and BJMM [14–16], which measure security primarily in terms of bit operations and typically do not account for memory requirements or large-scale parallelization. As with other code-based cryptosystems, the proposed construction relies on sufficiently large parameter sets; smaller parameters may permit exhaustive search or structural attacks and are therefore not intended to provide cryptographic security. Accordingly, we consider only parameter ranges for which generic ISD attacks are believed to dominate.

The complexity analyses presented in [14–16] typically consider decoding instances in which the Hamming weight $\text{wt}(\boldsymbol{e})$ of the target error vector is specified in advance. In the proposed construction, by contrast, the error weight $\boldsymbol{e}$ is not predetermined but follows a probability distribution governed by the publicly known injection probability $\varepsilon$. Consequently, an adversary must account for a range of possible error weights rather than a single fixed value. Although this uncertainty may affect the implementation of generic decoding strategies, its contribution to the overall attack complexity must be evaluated in view of the concentration of the error-weight distribution around its expected value. Furthermore, the injected errors are generated independently and randomly, without deliberately imposed algebraic or positional constraints that might otherwise provide exploitable information to an adversary.

The potential impact of quantum computation on information-set decoding has also been investigated extensively. Quantum search techniques, including Grover's algorithm [17], can accelerate certain computational steps, potentially providing quadratic improvements over corresponding exhaustive-search procedures. However, no general exponential quantum speedup for generic ISD is currently established. Accordingly, quantum security estimates for code-based cryptosystems are commonly derived by incorporating known quantum algorithmic improvements into established classical decoding-attack models.

For a quantitative comparison with conventional code-based cryptosystems, we employ the ISD complexity measure considered in [17]. Given a binary linear code characterized by parameters $(N, K, t)$, the classical attack complexity, denoted by $C_{\text{ISD}}$, is expressed in terms of the expected number of iterations required to identify an information set satisfying the decoding conditions. In the present analysis, this complexity is approximated by

$$C_{\text{ISD}} \sim \frac{\binom{N}{K}}{0.29\binom{N-t}{K}} \tag{31}$$

For quantum computing, the corresponding complexity, denoted by $C_{\text{QISD}}$, becomes

$$C_{\text{QISD}} \sim \sqrt{\frac{\binom{N}{K}}{0.29\binom{N-t}{K}}} \tag{32}$$

Each quantum iteration involves a function evaluation requiring $O(N^3)$ qubit operations.

We now apply Equation (31) to estimate the ISD complexity of a Goppa-code-based cryptosystem, using the widely adopted parameter set $(N, K, t) = (8192, 6528, 128)$ as a reference, and compare it with the proposed MPC framework at a comparable key size (~50 Mbits). Public-key size is measured as the total number of stored bits required to represent the dense binary parity-check matrix without compression. Although the parameter $\varepsilon$ is publicly known, the actual number of errors in the plaintext vector $\boldsymbol{e}$ is not revealed. For a conservative comparison, however, we assume that the effective number of errors in the MPC scheme is fixed at $\varepsilon N$. Substituting the parameters of the (8192, 6528, 128) Goppa code into Equation (31) yields

$$C_{\text{ISD}}(\text{Goppa}) \approx \frac{\binom{8192}{6528}}{0.29\binom{8192-128}{6528}} \approx 2.74 \times 10^{84} \tag{33}$$

For an MPC construction with a comparable key size (~35 Mbits), we may choose $N = 8200$ and $N - K = 4300$. Selecting the degree-14 CC polynomials

$$\boldsymbol{p}_0(x) = 55751, \boldsymbol{p}_1(x) = 66323 \tag{34}$$

expressed in octal form, yields a code with $\text{d}_{free} = 20$. Choosing $\boldsymbol{q}(x)$ of degree 186 gives

$$p + q = 200.$$

For these parameters, selecting $\varepsilon = 0.07$ produces approximately 574 errors in an 8200-bit error vector. This error rate lies well within the correction capability of the selected CC, which corrects up to 9 errors in a 30-bit window, making decoding failures highly unlikely.

By contrast, incorrectly unmasked candidates are decoded, as discussed in Section 2, to vectors lying at a Hamming distance of approximately

$$0.11 \times 8200 \approx 902$$

from the received vector. This distance is substantially larger than the expected 574-error radius of the valid plaintext, placing such candidates well outside the decoder's effective decoding radius. This separation enables reliable discrimination between the correct plaintext and incorrect candidates. Consequently, the valid plaintext is identified with overwhelming probability, while incorrect candidates are systematically rejected.

Under these assumptions, the estimated ISD complexity of the proposed MPC cryptosystem is

$$C_{\text{ISD}}(\text{MPC}) \approx \frac{\binom{N}{K}}{0.29\binom{N-\varepsilon N}{K}} = \frac{\binom{8200}{4300}}{0.29\binom{8200-574}{4300}} \approx 1.44 \times 10^{196} \tag{35}$$

This corresponds to an estimated increase in ISD attack complexity by a factor of approximately

$$\frac{C_{\text{ISD}}(\text{MPC})}{C_{\text{ISD}}(\text{Goppa})} \approx 0.52 \times 10^{112} \approx 2^{371}$$

relative to the Niederreiter and Classic McEliece parameter set considered in Equation (33). For quantum ISD (QISD), the improvement is approximately $2^{185}$, consistent with the square-root speedup provided by Grover-type quantum search.

The probability of decoding failure, and hence the need for retransmission, can also be estimated directly. For example, the decoder fails if more than 9 errors occur within a 30-bit window. At an error probability of $\varepsilon = 0.07$, the probability of this event is approximately

$$1.6 \times 10^{-6}$$

Over 274 windows, corresponding to a ciphertext length of approximately 8,200 bits, the probability of successful decoding is therefore

$$(1 - 1.6 \times 10^{-6})^{274} \approx 0.9995$$

This demonstrates that the proposed MPC cryptosystem maintains a very high probability of successful decryption even for ciphertexts spanning thousands of bits under fully random error injection.

We note that low-rate public codes can correct a larger fraction of errors than high-rate codes. However, their increased redundancy may adversely affect both efficiency and security in code-based cryptosystems, as indicated by (31). When $K \ll N$, the large number of parity constraints, $N-K$, may be exploited to accelerate decoding attacks [18]. Consequently, the code rate is an important design parameter in selecting the underlying CC. In practice, a code rate close to 1/2, i.e., $N-K \approx K$, provides a good balance between security and implementation efficiency.

Finally, we examine the computational complexity of decryption. Schöffel et al. [19] presented a hardware/software co-design implementation of the Hamming Quasi-Cyclic (HQC) cryptosystem for IoT edge devices, demonstrating that code-based cryptography can provide a practical alternative to lattice-based schemes in resource-constrained environments. Similarly, [20] introduced an FPGA-based hardware accelerator for HQC post-quantum cryptography, implementing key generation, encapsulation, and decapsulation with substantial performance gains through tight integration with a RISC-V core.

In the proposed MPC cryptosystem, the dominant contribution to the decryption complexity arises from syndrome-trellis decoding. Other operations, such as polynomial division and syndrome unmasking, are performed on the entire ciphertext but incur negligible computational cost compared with the per-bit processing carried out by the syndrome-trellis decoders. To quantify the decoding complexity, we evaluate the number of Add–Compare–Select (ACS) operations required per decrypted ciphertext bit. These operations are highly amenable to efficient hardware and software implementation, enabling scalable high-throughput realizations.

Assume that the MPC cryptosystem employs a CC with memory $p$ together with a rank-$l$ masking matrix. The decryption process then requires $2^l$ parallel syndrome-trellis decoders, each operating with $2^p$ ACS units per bit. Consequently, the total ACS complexity per ciphertext bit is $2^{l+p}$. This complexity is independent of the plaintext length and therefore scales linearly with the ciphertext size, ensuring predictable performance for arbitrarily long messages.

For example, using the CC defined by (34) with $l = 6$ and memory $p = 14$, the total number of ACS operations per decrypted ciphertext bit is

$$2^{l+p} = 2^{20}$$

which remains well within the capabilities of modern commercial processors and dedicated hardware accelerators, including those integrated into contemporary mobile devices.

## 8. CONCLUSION

This paper has presented a new approach to Niederreiter-type post-quantum cryptography that combines high-memory convolutional codes, dense matrix masking, and secret linear transformations within a unified public-key framework. By replacing conventional algebraic block-code constructions with masked convolutional parity-check matrices, the proposed method introduces greater flexibility in code selection, error-correction capability, and cryptographic parameter design. The resulting public matrices exhibit dense, random-like characteristics intended to conceal the underlying code structure, while independently generated error patterns provide an additional degree of flexibility in the encryption process.

A central contribution of this work is the development of a directed-graph decryption architecture based on syndrome-dependent trellises. Unlike conventional algebraic decoding methods, the proposed approach dynamically assembles an array of syndrome trellises from predefined building blocks, enabling the legitimate recipient to reconstruct candidate error vectors and resolve masking-induced ambiguities through minimum-Hamming-weight selection. For fixed code parameters and a bounded number of candidate trellises, this procedure achieves decoding complexity that scales linearly with the plaintext length.

The cryptanalytic evaluation indicates that the proposed construction can offer substantially higher estimated resistance to generic information-set decoding attacks than selected configurations of conventional Niederreiter and Classic McEliece cryptosystems. For the parameter sets examined, the estimated attack-complexity advantages exceed factors of $2^{370}$ for classical adversaries and $2^{185}$ for quantum adversaries. These results are conditional on the assumed absence of more efficient specialized attacks.

Beyond the estimated security margins, the framework supports variable-length plaintext representations and offers a regular decoding architecture suitable for parallel processing and high-throughput hardware or software implementation. Taken together, these properties establish masked high-memory convolutional codes with directed-graph decryption as a promising direction for further investigation in post-quantum public-key cryptography, particularly for applications requiring scalable processing and flexible cryptographic configurations.

## AUTHOR

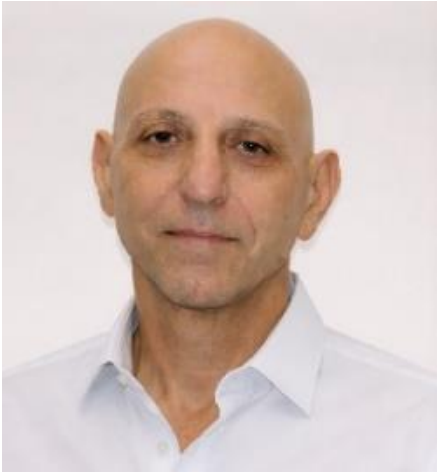

**Meir Ariel** received the B.Sc. and M.Sc. degrees (both with honors) in Electrical Engineering and the Ph.D. degree in Algebraic Group Theory from Tel Aviv University, Israel. He has more than 30 years of research and development experience in signal processing, wireless communications, information theory, cryptography, and space technologies, holding leadership positions in both industry and the public sector. Between 1999 to 2013, he served as CEO of several technology companies specializing in computer vision, Voice over IP (VoIP), and financial technologies (FinTech). Since 2013, he has served as Director General of the Herzliya Science Center. In 2018, he founded the Space Engineering Center at Tel Aviv University, where he currently serves as its Head. Under his leadership, the Center has developed and launched 24 nanosatellites for scientific research and experimental space communications. He holds 16 patents in information theory and signal processing and has served on national advisory committees in science and education. His honors include the Marco Polo Society Award (2018) and recognition by Israel's Ministry of Science and Technology as one of the country's 60 pioneering inventors (2016).